%% file: main_bamboo.tex
\documentclass[11pt]{article}
\input{packages}

\usepackage{tcolorbox}

\input{defines}

\date{}

\begin{document}
\input{bamboo_titleauth}

\maketitle
\sloppy


\begin{abstract}
    In the bamboo trimming problem, an adversary chooses fixed growth rates for $n$ initially $0$-height bamboos; bamboo $i$ grows by $h_i$ every time step, with $\sum_i h_i$ normalized to $1$. The player then selects a single bamboo, each time step, whose height gets instantly reduced to $0$, with the goal of minimizing the backlog, i.e., the supremum of the height of the tallest bamboo over all time steps.
    Past work has shown that the best possible worst-case guarantee for bamboo trimming is $2$.

    The \textbf{greedy} algorithm, which always selects the tallest bamboo, has been shown in previous work to be asymptotically optimal. D'Emidio, Di Stefano, and Navarra conjectured that \textbf{greedy} achieves the optimal worst-case backlog of $2$. A series of works have steadily improved the best-known upper bound for \textbf{greedy} to its current value of $4$, and the conjecture was additionally supported by prior computer experimentation. 
    
    In this paper, we disprove the conjecture by exhibiting an instance of $2702$ bamboos on which \textbf{greedy} reaches height $2.076$. This gives the first lower bound above $2$ for the worst-case backlog of \textbf{greedy} in bamboo trimming. We also introduce a \textbf{Deadline-Driven/Greedy} hybrid that is worst-case optimal for bamboo trimming and the fixed-rate cup game and achieves backlog $O(\log n)$ in the general cup game. This is the first algorithm to achieve asymptotically optimal performance in all three settings.
\end{abstract}

\newtheorem{claim}{Claim}

\thispagestyle{empty}

\newpage
\setcounter{page}{1}

\section{Introduction}

In the \defn{bamboo trimming problem} \cite{GasieniecKlLe17}, $n$ bamboos start at height $0$ and grow at fixed rates that sum to $1$. At each step, the bamboos grow and the player then cuts one of them back to height $0$. The player seeks to minimize the \defn{backlog}, the supremum over all steps of the height of the tallest bamboo just before the cut. The \textbf{greedy} algorithm always cuts a tallest bamboo. This paper seeks to answer the following question: does this simple rule give the best possible worst-case guarantee?

This question is motivated by the closely related \defn{cup game}~\cite{Liu69, LiuLa73, BaruahCoPl96,GasieniecKlLe17,BaruahGe95,LitmanMo11,LitmanMo05,MoirRa99,BarNi02,GuanYi12,Liu69, LiuLa73, AdlerBeFr03, LitmanMo09, DietzRa91,BenderFaKu19, Kuszmaul20, tailsize, BenderKu20, Goldwasser10,AzarLi06,RosenblumGoTa04,Gail93, BaruahCoPl96,AdlerBeFr03,LitmanMo09, AmirFaId95,DietzRa91,DietzSl87,AmirFr14,Mortensen03,GoodrichPa13,FischerGa15,Kopelowitz12,BenderDaFa20, BodlaenderHuKu12}. The game starts with $n$ empty cups. At each step, an adversary distributes one unit of water among them. The player then removes one unit from a single cup, or empties it if it contains less than one unit. We again measure heights just before the player acts. In this game, \textbf{greedy} selects a fullest cup and is worst-case optimal. Bamboo trimming arises when the adversary uses the same fill rates at every step and the player empties the selected cup (two modifications known as fixed-rates and resource augmentation respectively). See~\cite{Kuszmaul20} for a detailed discussion of the related work in the cup game literature.

For bamboo trimming, the best possible worst-case backlog is $2$~\cite{BaruahCoPl96,Liu69, LitmanMo09, Kuszmaul22}.
D'Emidio, Di Stefano, and Navarra~\cite{DEmidioStNa19} conjectured, on the basis of an extensive computer search, that \textbf{greedy} guarantees backlog at most $2$.
The best known upper bound for \textbf{greedy} in this setting improved from the baseline of $O(\log n)$~\cite{DietzSl87, AdlerBeFr03} to $9$~\cite{BiloGuLe20} and then to $4$~\cite{Kuszmaul22}.

\subsection{Our Results}

In \secref{lower_bound}, we disprove the conjectured~\cite{DEmidioStNa19} optimality of greedy by exhibiting an instance of $2702$ bamboos on which \textbf{greedy} reaches height $2.076$.

We also give a single \textbf{Deadline-Driven/Greedy} hybrid algorithm that achieves the optimal worst-case backlog of $2$ in both bamboo trimming and the fixed-rate cup game. In the general cup game, its worst-case backlog is within one unit of optimal (see Figure~\ref{fig:bounds}).

A preliminary version of these results appeared in \cite{JasinskaKuLe26v1}.

\subsection{Other Related Work}

The \textbf{greedy} algorithm has also received considerable attention in the fixed-rate cup game, a variant of the cup game where the adversary must select some fixed rates for the cups ahead of time. Although the optimal worst-case backlog is $O(1)$~\cite{BaruahCoPl96,GasieniecKlLe17,BaruahGe95,LitmanMo11,LitmanMo05,MoirRa99,BarNi02,GuanYi12,Liu69, LiuLa73}, the \textbf{greedy} algorithm is unable to improve in the fixed-rate setting over the cup game, still achieving backlog $\Theta(\log n)$~\cite{AdlerBeFr03}.

One of the building blocks of our hybrid algorithm is the \textbf{Deadline-Driven Strategy}, a scheduling algorithm that achieves the optimal worst-case backlog of $2$ in both the fixed-rate cup game and the bamboo setting. The \textbf{Deadline-Driven Strategy}, first studied in the late 60s by Liu and Layland \cite{Liu69, LiuLa73}, selects the cup that will soonest achieve height $2$ of those that have height at least $1$. One of the consequences of the proofs of \cite{LitmanMo09} is that the algorithm is worst-case optimal. The \textbf{Deadline-Driven Strategy} was introduced and analyzed directly in the bamboo and fixed-rate cup game settings by \cite{Kuszmaul22}.

On a given bamboo instance, the optimal backlog can be less than $2$. A separate line of work compares the backlog of a schedule with the optimum for that same instance and gives progressively better approximation ratios~\cite{GasieniecKlLe17, mishra26, pinwheel2, pinwheel3, GasieniecJuKl24, HohneSt23, Kawamura24, kleinbergMi26}.

A number of generalizations of bamboo trimming have also been studied in recent years. Mendoza-Cadena, Merino, Nielsen, and Schewior \cite{mendozacadena_et_al:LIPIcs.ICALP.2026.142} prove that backlog $2$ is achievable when, intuitively speaking, the sets of schedulable bamboos form a matroid. Gąsieniec, Smith, and Wild introduce a (non-matroid) graph-based generalization known as polyamorous scheduling \cite{gasieniecSmWi24, biktairov2025simple}.

\begin{figure}
    \centering
    \begin{tabular}{|l|p{2.8cm}|p{2.5cm}|p{2.6cm}|}
        \hline
        Setting & Fixed-rate Cup Flushing Game (Bamboo) & Fixed-rate Cup Game & Cup Game and \newline Cup Flushing Game \\
        \hline
        Optimal & 2 \hspace*{\fill}\cite{BaruahCoPl96}~~ & 2 \hspace*{\fill}\cite{BaruahCoPl96} & $H(n-1) + 1$ \hspace*{\fill}\cite{DietzSl87, AdlerBeFr03} \\
        \hline
        Greedy & $\mathbf{2.076} \leq x \leq 4$ \hspace*{\fill}\cite{Kuszmaul22} & {\small \mbox{$\leq H(n-1) + 1$}} \hspace*{\fill}\cite{AdlerBeFr03} & $H(n-1) + 1$ \hspace*{\fill}\cite{DietzSl87, AdlerBeFr03} \\
        \hline
         Deadline-driven  & $2$ \hspace*{\fill}\cite{Kuszmaul22, LiuLa73, BaruahCoPl96, LitmanMo05} & $2$  \hspace*{\fill}\cite{Kuszmaul22, LiuLa73, BaruahCoPl96, LitmanMo05} & Undefined ($\infty$) \\
        \hline
        \textbf{Deadline/Greedy Hybrid} & $\mathbf{2}$ & $\mathbf{2}$ & {\small \mbox{$\leq \mathbf{H(n-1) + 2}$}} \\
        \hline
    \end{tabular}
    \caption{Current bounds on worst-case backlog. Here $H(k)=\sum_{i=1}^{k}1/i$ with $H(0)=0$. Bolded text indicates our contribution.}
    \label{tab:comparison}
\label{fig:bounds}
\end{figure}

\section{Greedy is not Optimal}

\label{sec:lower_bound}

In this section, we disprove the conjecture of \cite{DEmidioStNa19} that \textbf{greedy} guarantees backlog at most $2$ in the bamboo trimming problem. Recall that the adversary fixes the growth rates in advance and that cutting a bamboo resets its height to $0$.

We number time steps from $0$ and measure heights after growth, just before the cut. The backlog is the supremum, over all time steps, of the height of the tallest bamboo. At time step $t$, a bamboo of growth rate $h$ has height $(t+1)h$ if it has never been cut, and $(t-s)h$ if it was last cut at time step $s$.

\paragraph{Warm-up.}
We first give a simpler example in which \textbf{greedy} exceeds height $2$.
    Take $2000$ bamboos. The first two have growth rates $0.5+\varepsilon$ and $0.3+\varepsilon$, respectively, and each of the remaining $1998$ bamboos has growth rate $\frac{0.2-2\varepsilon}{1998}$. We set $\varepsilon = 10^{-4}$, so each slow bamboo grows by exactly $0.0001$ per step. In this warm-up, we break ties in favor of the faster bamboo.
    On this instance, the fastest bamboo reaches height $2+4\varepsilon=2.0004$.
    The cuts leading to the first such peak are as follows.
    \begin{itemize}
        \item \textbf{Greedy} alternates between the first and second bamboos through step $6002$. At step $6001$, the second bamboo wins a tie with the slow bamboos at height $0.6002$. The first slow bamboo is cut at step $6003$.
        \item At steps $6002$, $9003$, $10002$, and $12004$, the uncut slow bamboos first exceed heights $0.6002$, $0.9003$, $1.0002$, and $1.2004$, respectively. At step $12003$, the second bamboo again wins a tie with the slow bamboos at height $1.2004$. 
        To keep the maximum height below $2$, the player must cut the first bamboo at least once every $3$ steps and the second at least once every $6$ steps. As the slow bamboos grow taller, \textbf{greedy} spends more steps cutting them. 
        \item \textbf{Greedy} cuts the second bamboo at step $12008$, a slow bamboo at step $12009$, and the first bamboo at step $12010$. At this point, the $105$ uncut slow bamboos each have height $1.2011$.
        \item At steps $12011$ and $12012$, \textbf{greedy} cuts slow bamboos of heights $1.2012$ and $1.2013$, respectively, since they are taller than both fast bamboos.
        \item At step $12013$, the first bamboo has height $3\cdot 0.5001=1.5003$, and the second has height $5\cdot 0.3001=1.5005$. Thus \textbf{greedy} cuts the second bamboo.
        \item At step $12014$, the first bamboo reaches height $4\cdot 0.5001=2.0004$.
    \end{itemize}
    The key is that four steps of growth at rate $1/2+\varepsilon$ suffice to exceed height $2$. After cutting the first bamboo at step $12010$, \textbf{greedy} spends two steps cutting slow bamboos. On the third step, the second bamboo is taller than the first by just $2\varepsilon$. This gives the first bamboo the fourth step it needs.
    
    We now use the same idea with three fast bamboos to obtain a lower bound of $2.076$.

\begin{theorem}
The worst-case backlog of \textbf{greedy} in the bamboo trimming problem is at least $2.076$. Thus \textbf{greedy} is not worst-case optimal.
\end{theorem}
    
\begin{proof}
   Take $2702$ bamboos. The first three have growth rates $0.415+\epsilon$, $0.185-2\epsilon$, and $0.165-2\epsilon$, respectively, and each of the remaining $2699$ bamboos has growth rate $\frac{0.235+3\epsilon}{2699}$. We set $\epsilon=2\cdot 10^{-4}$, so the three fast bamboos grow by $0.4152$, $0.1846$, and $0.1646$ per step, respectively.
   We trace the execution of \textbf{greedy} through step $15110$.\footnote{The cuts can be checked using integer arithmetic. Multiply all growth rates by $5000\cdot2699$ and start with all heights equal to $0$. At each step, add the scaled rates, record the maximum height, and reset one tallest bamboo to $0$. Through step $15110$, only slow bamboos tie for the maximum. These ties do not affect the multiset of heights, since all slow bamboos have the same growth rate.}
   \begin{itemize}
   \item At steps $0$ and $1$, \textbf{greedy} cuts the fastest bamboo.
   \item From step $2$ through step $7543$, \textbf{greedy} cuts the first bamboo at every odd step. At even steps it alternates between the second and third bamboos, starting with the second.
   \item At step $7542$, the slow bamboos surpass the height of $0.6584 = 4\cdot(0.165-2\epsilon)$. \textbf{Greedy} first cuts a slow bamboo at step $7544$, when the third bamboo would otherwise have been cut. From step $7542$ through step $15110$, at least one uncut slow bamboo exceeds height $0.6584$, so consecutive cuts of the third bamboo are at least $5$ steps apart.
   \item At steps $8459$ and $9512$, the uncut slow bamboos first exceed heights $0.7384 = 4\cdot(0.185-2\epsilon)$ and $0.8304 = 2\cdot(0.415+\epsilon)$, respectively.
   \item At step $14269$, the uncut slow bamboos first exceed height $1.2456$, three times the growth rate of the first bamboo. \textbf{Greedy} cuts the first bamboo every $4$ steps from step $14267$ through step $15087$.
   \item At step $15087$, \textbf{greedy} cuts the fastest bamboo for the last time before the first peak of $2.076$. At this point, $14$ uncut slow bamboos exceed height $8\cdot(0.165-2\epsilon)=1.3168$. 
   \item At steps $15088$ and $15089$, \textbf{greedy} cuts slow bamboos. At step $15089$, the tallest fast bamboo is the third, at height $1.3168$, still below the uncut slow bamboos.
   \item At step $15090$, the three fast bamboos have grown for $3$, $8$, and $9$ steps since their last cuts at steps $15087$, $15082$, and $15081$, respectively. Their heights are therefore $1.2456$, $1.4768$, and $1.4814$, so \textbf{greedy} cuts the third bamboo.
   \item At step $15091$, the first bamboo has height $4(0.415+\epsilon)=1.6608$. The second has height $9(0.185-2\epsilon)=1.6614$, just $0.0006$ more, so \textbf{greedy} cuts the second bamboo.
   \item At step $15092$, the first bamboo reaches height $5(0.415+\epsilon)=2.075+5\epsilon=2.076$, proving the claimed lower bound.
   \item The same six-step pattern of cuts repeats at steps $15096$ through $15101$ and $15105$ through $15110$. The maximum height again reaches $2.076$ at steps $15101$ and $15110$.
   \end{itemize}
\end{proof}
\subsection{Discussion}

Both examples have a few fast bamboos that account for most of the total growth, along with many slow bamboos of equal growth rate. The slow bamboos delay the cuts of the fast ones. Eventually, two fast bamboos are nearly equal in height, and the slower of the two is slightly taller. By cutting it first, \textbf{greedy} gives the faster bamboo one more step to grow. We call this effect a \emph{slingshot}.
In the warm-up, the second bamboo is taller than the first by $2\varepsilon$ at time step $12013$, allowing the first to grow for a fourth step. In the $2702$-bamboo instance, \textbf{greedy} cuts the third bamboo at step $15090$. At step $15091$, the second bamboo is taller than the first by $0.0006$, allowing the first to grow for a fifth step.

We found more than $20$ distinct growth-rate distributions of this form for which \textbf{greedy} exceeded height $2$. To generate these instances, we chose integer weights for the fast bamboos, assigned weight $1$ to each slow bamboo, and normalized the weights to sum to $1$. Most of our counterexamples came from sampling the two fast weights uniformly from $[2500,5000]$ and $[1250,2500]$, respectively, or the three fast weights uniformly from $[800,2500]$, $[1200,2500]$, and $[2500,5000]$, respectively.
To obtain our strongest example, we added small random perturbations to the fast growth rates and renormalized all rates to sum to $1$. We kept a change only if it increased the maximum height observed in the simulation.

All of our counterexamples had between $1200$ and $3000$ bamboos. We found no counterexamples when we tested similar distributions with substantially fewer or more bamboos. The earlier experiments of \cite{DEmidioStNa19} covered only $n\leq 35$, well below the size of our examples.

We also tested exponentially decaying, polynomial, harmonic, and other randomly generated growth rates. In these experiments, the maximum height never exceeded $2$. 

How often can the maximum height exceed $2$? In the warm-up, it exceeds $2$ at exactly $21$ time steps, namely $12014+10k$ for $k=0,\ldots,20$. In the $2702$-bamboo instance, it exceeds $2$ only at time steps $15092$, $15101$, and $15110$.\footnote{For the warm-up, scale all rates by $10^4$ and use the stated tie rule. For the second example, use the integer rates from the proof. In each simulation, record the heights of the fast bamboos in index order and those of the slow bamboos in sorted order immediately after each cut. In the warm-up, the states after steps $20224$ and $20256$ coincide, and the maximum pre-cut height during the intervening cycle is $1.2004$ in the original units. In the second example, the states after steps $113007$ and $122523$ coincide, and the corresponding maximum is $1.2922$. The subsequent cuts therefore repeat up to a permutation of the slow bamboos.} It remains open whether a fixed instance can force \textbf{greedy} above height $2$ infinitely often.

\subsection{A Hybrid Algorithm}

We present a simple algorithm, the \textbf{Deadline-Driven Greedy Hybrid}, (see Figure \ref{fig:OurAlg}) that achieves exactly optimal backlog in the bamboo game and fixed-rate cup game,
while achieving backlog within an additive $O(1)$ in both the variable-rate cup game and cup-flushing game.

\begin{figure}[t!]
\begin{tcolorbox}[standard jigsaw, opacityback=0]

\noindent{}\hspace{-3pt}{\bf Deadline-Driven/Greedy Hybrid}

\noindent At every time $t$, the player executes the following:
\begin{itemize}
\item  If $\max_i |b_i|_t < 2$, then execute the \textbf{Deadline-Driven Strategy}, assuming the fill rates are constant.
\item  Else, execute the \textbf{greedy} algorithm.
\end{itemize}

\end{tcolorbox}
\vspace{-8pt}\caption{\textbf{Deadline-Driven/Greedy Hybrid} algorithm.}  
\label{fig:OurAlg}\vspace{-0pt}
\end{figure}

One way to think about this algorithm is that it is simply the \textbf{Deadline-Driven Strategy}, with a backstop of the \textbf{greedy} algorithm in case the \textbf{Deadline-Driven Strategy} fails to maintain a backlog below $2$.

\begin{theorem}
    This algorithm achieves the optimal worst-case backlog of $2$ for bamboo trimming and the fixed-rate cup game. In the variable-rate cup game, its backlog is at most $H(n-1)+2$, within one unit of the optimal worst-case backlog of $H(n-1)+1$.
\end{theorem}

\begin{proof}
    In the fixed-rate settings, the \textbf{Deadline-Driven Strategy} will always maintain backlog less than $2$~\cite{Kuszmaul22, LiuLa73, LitmanMo09}. Thus the hybrid algorithm is optimal in those settings. 

    In the variable-rate cup game, fix a step $t$ at which the maximum height just after filling is at least $2$. Let $s\leq t$ be the first step of the maximal consecutive run ending at $t$ in which the hybrid uses its \textbf{greedy} branch. At step $s-1$, every cup had height below $2$ before removal. Thus, just before the fill at step $s$, every cup has height below $2$ and at least one cup has height below $1$. In particular, the total height is below $2n-1$.

    Starting from these bounds, the standard analysis of \textbf{greedy}~\cite{AdlerBeFr03, DietzSl87} applies to steps $s$ through $t$ with the height bounds increased by one unit per cup. The maximum height at step $t$ is therefore at most $H(n-1)+2$, within one unit of the optimal worst-case backlog of $H(n-1)+1$.
\end{proof}

\section{Acknowledgments}
The authors would like to thank Michael A. Bender for his mentorship and advice during this project.

This research was supported by NSF Grant CCF-2330048, BSF Grant 2024233, and a Simons
Investigator Award. J. Kuszmaul was supported by an MIT Akamai Presidential Fellowship.

\section*{AI Disclosure} LLMs were not used in this research project. All mathematical content was human-generated, as was the python code use to improve the lower bound. Light editing of subsequent versions of this manuscript were assisted by LLM agents (specifically ChatGPT).

\bibliographystyle{plain}
\bibliography{./all}
\clearpage
\appendix
\end{document}

%% file: packages.tex
\usepackage{amsthm}
\usepackage[T1]{fontenc}
\usepackage{relate}
\usepackage{pgfplots}
\usepackage{pgfplotstable}
\pgfplotsset{compat=1.8}
\usepackage[aboveskip=8pt,belowskip=-4pt]{caption}
\usepackage{subcaption}
\usepackage{xspace} 
\usepackage[margin=1in]{geometry}
\usepackage{textcomp}
\usepackage{balance}  
\usepackage{xcolor}
\usepackage{amsmath}
\usepackage{algorithm}
\usepackage{algorithmicx}
\usepackage{cite}
\usepackage{float}
\usepackage{siunitx}
\usepackage{graphicx}
\usepackage{xspace}
\usepackage{thm-restate}
\usepackage{tcolorbox}
\usepackage{balance}  
\usepackage{booktabs} 

\usepackage{marginnote} 
\usepackage{url}
\usepackage{amssymb}
\usepackage{enumitem}
\graphicspath{{./fig/}}
\usepackage{mathtools}
\usepackage[noend]{algpseudocode}
\newtheorem{theorem}{Theorem}

\usepackage{comment}
\usepackage{color}
\usepackage{hyperref}
\hypersetup{hidelinks}
\usepackage{cleveref}
\usepackage{tikz}
\usetikzlibrary{fadings}

\usepackage{titling}
\thanksmarkseries{arabic}

%% file: defines.tex
\newcommand{\punt}[1]{}

\makeatletter
\makeatletter
\def\@copyrightspace{\relax}
\makeatother

\newcommand{\defn}[1]       {{\textit{\textbf{\boldmath #1}}}}

\date{}

\newif\ifcomments
\commentsfalse

\renewcommand{\epsilon}{\varepsilon}

\newcommand{\secref}[1]         {Section~\ref{sec:#1}}



%% file: bamboo_titleauth.tex
\title{Greedy is not Optimal for Bamboo Garden Trimming}
\author{Kalina Jasińska\\University of Cambridge \and John Kuszmaul\\MIT}